\documentclass[11pt,letterpaper]{article}
\usepackage{systeme} 
\usepackage[utf8]{inputenc}
\usepackage{multirow} 
\usepackage{booktabs} 
\usepackage[english]{babel}
\usepackage{amsmath}
\usepackage{amsfonts}
\usepackage{amssymb}
\usepackage{lmodern}
\usepackage{graphicx}
\usepackage[small,bf]{caption} 
\usepackage[margin=2.5cm]{geometry}
\usepackage{framed} 
\usepackage{color} 
\usepackage{wrapfig}\definecolor{shadecolor}{RGB}{220,220,220} 
\usepackage{float} 
\usepackage{array} 
\usepackage{caption} 
\usepackage{microtype}
\usepackage{titlesec}
\usepackage{tcolorbox} 
\titleformat{\section}
  {\large\bfseries}
  {\thesection}{1em}{}
\titleformat{\subsection}
  {\normalsize\bfseries}
  {\thesubsection}{1em}{}
\titlespacing*{\section}{0pt}{16pt}{6pt}
\titlespacing*{\subsection}{0pt}{12pt}{4pt}

\author{Jorge Pinochet}
\title{\fontsize{16}{20}\textbf{Beyond the speed of light: Teaching special relativity \\ with tachyons}}
\begin{document}

\author{Jorge Pinochet$^{*}$\\ \\
 \small{$^{*}$\textit{Department of Physics, Centro de Desarrollo de Investigación CEDI-UMCE}}\\
 \small{\textit{Universidad Metropolitana de Ciencias de la Educación,}}\\
 \small{\textit{Av. José Pedro Alessandri 774, Ñuñoa, Santiago, Chile.}}\\
 \small{e-mail: jorge.pinochet@umce.cl}\\}

\date{}
\maketitle

\begin{center}\rule{0.9\textwidth}{0.1mm} \end{center}
\begin{abstract}
\noindent Tachyons are hypothetical particles with surprising properties that arise naturally when the formalism of special relativity is extended to the superluminal regime. In this work, we propose using tachyon physics as an educational resource to enrich the teaching of special relativity. Using only elementary mathematics, we analyze concepts such as tachyon energy, travel into the past, and causal paradoxes, showing how these topics can contribute to a better understanding of basic concepts such as the speed limit, spacetime diagrams, Lorentz transformations, and causality. We also discuss the main educational opportunities offered by this approach to contribute to a deeper understanding of the fundamental principles of special relativity.\\ \\

\noindent \textbf{Keywords}: Tachyons, special relativity, spacetime diagrams, causality, physics teachers.

\begin{center}\rule{0.9\textwidth}{0.1mm} \end{center}
\end{abstract}

\maketitle

\section{Introduction}

The traditional teaching of special relativity (SR) usually focuses on concepts such as time dilation, length contraction, the relativity of simultaneity, and the equivalence between mass and energy. Alongside these topics, the theory also offers less familiar scenarios that provide valuable opportunities to enrich the understanding of SR from a different and attractive perspective for students. Among these are \textit{tachyons} (from Greek $\tau\alpha\chi\acute{v}$, ``rapid''), hypothetical particles that always travel at speeds greater than that of light [1].\\

The extraordinary properties attributed to tachyons have aroused the interest of both physicists and science fiction writers for decades [2]. Although there is currently no experimental evidence for their existence, tachyons arise naturally when the mathematical formalism of SR is extended to the superluminal regime and constitute a pedagogically useful scenario for exploring some of the more subtle aspects of Einstein's theory.\\

The use of thought experiments and hypothetical scenarios is a widely used strategy in physics education to promote scientific thinking [3]. In this context, the interest of tachyons does not lie in whether they actually exist, but rather in the fact that their peculiar behavior requires the principles of SR to be applied in striking and unconventional situations. The purpose of this work is to present a supporting material for teaching SR aimed at physics teachers and undergraduate students. Its main contribution does not lie in presenting new results on tachyon physics, but rather in selecting and presenting in a simple way those topics that offer the greatest potential for enriching the teaching of SR. This work can also be regarded as a friendly introduction to tachyon physics for physics teachers and undergraduate students.\\

Using only high-school algebra, we analyze the three topics that tend to arouse the greatest interest: tachyon energy, tachyon travel into the past, and causal paradoxes. Finally, we discuss the educational opportunities offered by tachyon physics for teaching SR.

\section{Tachyons, luxons, and bradyons}

SR is one of the pillars of modern physics and has been verified with an extraordinary level of accuracy. SR is based on two postulates [4]: the first states that the laws of physics are the same for all inertial observers (undergoing uniform rectilinear motion). The second postulate states that the speed of light in vacuum, $c = 3 \times 10^{8}\,\mathrm{m\,s^{-1}}$, is a universal constant, independent of the state of motion of the light source or receiver.\\

We see that, at least explicitly, SR does not prohibit objects from moving at superluminal speeds. Where, then, does the idea that SR imposes such a prohibition come from? It comes from the equations derived from its postulates. One of these equations states that, as the speed $v$ increases, the total energy $E$ of a free particle with rest mass $m$ is given by [1]:

\begin{equation}
E = \frac{mc^2}{\sqrt{1-v^2/c^2}} = \gamma mc^2,
\label{eq:energy}
\end{equation}

where $mc^2$ is the energy contained in the mass of the particle. As usual in relativistic physics, we have defined the gamma factor or Lorentz factor as $\gamma = 1/\sqrt{1-v^2/c^2}$. From Eq.~(1), we observe that, when $v \rightarrow c$, $E \rightarrow \infty$. This means that we need infinite energy to make a massive particle reach the speed of light.\\

At first sight, this result seems to reinforce the idea that the speed of light cannot be reached, much less exceeded. However, just as there are massive particles that always travel at speeds below $c$, in theory there could also be others that always travel at speeds greater than $c$. This was illustrated pictorially by the Indian physicist George Sudarshan, a pioneer in the study of tachyons [5,6]:\\

\begin{quote}
Suppose a demographer calmly asserts that there are no people North of the Himalayas, since none could climb over the mountain ranges! That would be an absurd conclusion. People of central Asia are born there and live there: they did not have to be born in India and cross the mountain range. So with faster-than-light particles.
\end{quote}

If we imagine that the speed of light is the Himalayas, Sudarshan's description suggests that the particles of the universe can be divided into three categories: (1) \textit{bradyons} (from Greek: $\beta\rho\alpha\delta\acute{v}\varsigma$, ``slow''), which are massive particles that always move at speeds below $c$, such as protons, neutrons, and electrons; (2) \textit{luxons} (from Latin: \textit{lux}, ``light''), which are massless particles that can only move at the speed of light, such as photons; and (3) tachyons, which are particles that always move at speeds greater than $c$. In other words, tachyons are never at rest.\\

In the following section, we will explore some of the consequences that follow from assuming that particles moving at speeds greater than $c$ exist.

\section{Exploring the universe of tachyons}

Although a detailed analysis of tachyon physics is beyond the scope of this work, it is possible to gain an understanding of their main properties by analyzing the topics that attract the greatest interest and controversy: (1) tachyon energy, (2) tachyon travel into the past, and (3) causal paradoxes. In the following, we analyze each of these topics separately.

\subsection{Tachyon energy}

By definition, a tachyon always moves at a speed greater than $c$. If we impose this condition on Eq. (1), taking $v>c$, we see that the quantity under the square root becomes imaginary, and therefore $E$ also becomes imaginary:

\begin{equation} 
E = \gamma mc^2 =
\frac{mc^2}{\sqrt{-1 \left(v^2/c^2-1 \right)}}
=
\frac{mc^2}{i\sqrt{v^2/c^2-1}}.
\label{eq:2}
\end{equation}

Clearly, it makes no sense for the energy of a particle to be imaginary, since this prevents us from assigning it an empirical meaning. Energy must be a physically observable quantity and, therefore, real. This difficulty can be avoided by assuming that the rest mass of the tachyon is imaginary, $m=i\mu$, with $\mu$ real. Under this hypothesis, the energy becomes a real quantity:

\begin{equation}
E =
\frac{\mu c^2}{\sqrt{v^2/c^2-1}}.
\label{eq:3}
\end{equation}

Although an imaginary mass may seem strange at first sight, it should not be interpreted as a conventional rest mass. Unlike subluminal particles, a tachyon cannot reach rest, since its speed is always greater than $c$.\\

\begin{figure}[H]
\centering
\includegraphics[width=0.35\textwidth]{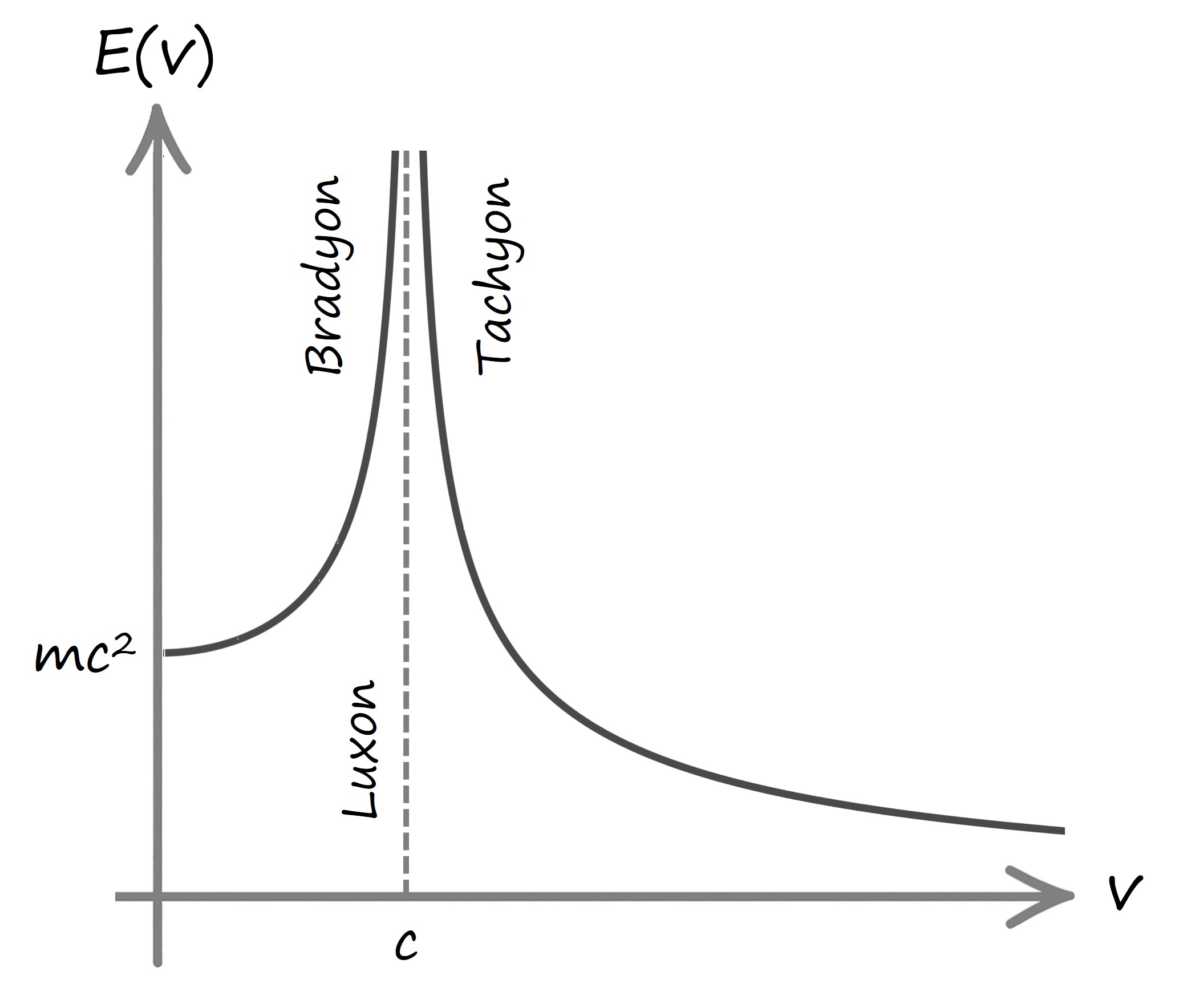}
\caption{Total energy $E$ versus speed $v$ for a bradyon and a tachyon.}
\end{figure}

When analyzing Eq. (3), we discover a surprising fact: for a tachyon, the energy increases as its speed decreases. In particular, when $v \rightarrow c$, $E \rightarrow \infty$, while for very large speeds $E$ approaches zero, as shown in the $E$ vs.\ $v$ graph in Fig. 1. The dashed vertical line corresponds to $v=c$, and in Sudarshan's analogy it represents the Himalayas. The curve to the left of $v=c$ shows the $E$ vs.\ $v$ relationship for a bradyon, while the curve to the right represents the $E$ vs.\ $v$ relationship for a tachyon. According to the analogy, bradyons inhabit the region to the left of the Himalayas, and tachyons the region to the right. For a bradyon, the minimum energy is $mc^2$, which is the energy contained in the rest mass of the particle. For a tachyon, there is no minimum energy, although for very large speeds $E$ approaches zero, as shown in the curve associated with tachyons in Fig. 1.\\

Finally, let us note that reducing the speed of a tachyon to the lower limit $c$ requires an infinite amount of energy. Thus, $c$ continues to be a limiting speed that cannot be crossed. As shown in Fig. 1, the total-energy curves for bradyons and tachyons approach the line $v=c$ asymptotically, but never reach it. If, for bradyons, the speed of light represents an upper speed limit, for tachyons it represents the lower limit. Consequently, the speed of light continues to act as an impassable barrier, both for subluminal and superluminal particles, although from opposite sides.

\subsection{Tachyon travel into the past}

The most surprising property of a tachyon is not that it has imaginary mass or that its energy increases as its speed decreases, but something much more intriguing: it can be observed traveling into the past by certain inertial observers. The simplest way to understand this is in geometric terms, using a spacetime diagram such as the one shown in Fig. 2.\\

The vertical axis of the diagram represents the time coordinate measured in units of distance, $ct$, and the horizontal axes represent the spatial coordinates, typically corresponding to $(x,y)$, since the $z$ coordinate cannot be represented. A diagram such as the one in Fig. 2, where the axes are mutually orthogonal, represents the viewpoint of an observer at rest relative to the reference frame.\\

\begin{figure}[H]
\centering
\includegraphics[width=0.35\textwidth]{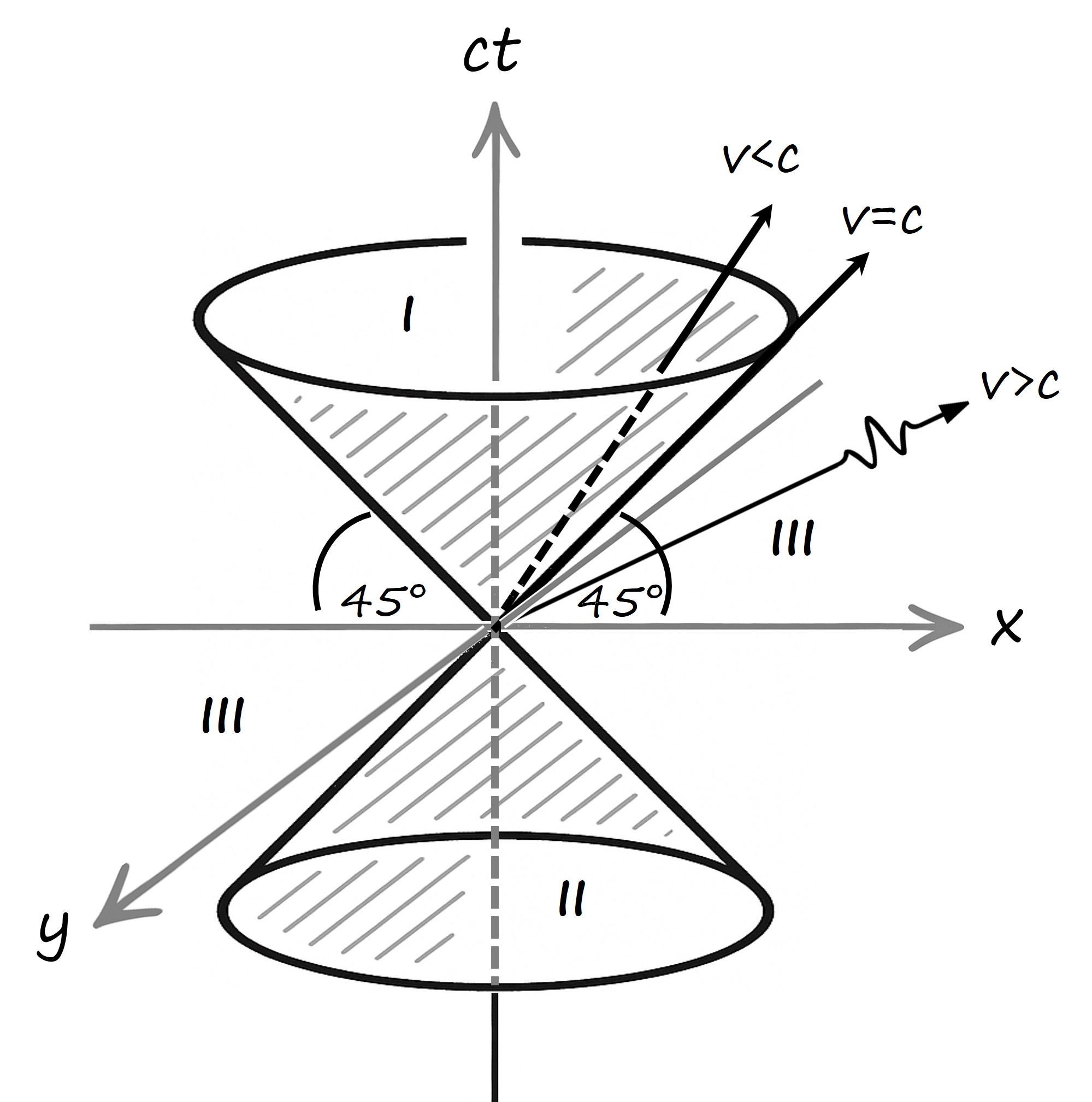}
\caption{Spacetime diagram showing the worldlines of a bradyon ($v<c$), a luxon ($v=c$), and a tachyon ($v>c$)}
\end{figure}

The region above the $xy$ plane corresponds to the future ($t>0$), while the region below corresponds to the past ($t<0$); the $xy$ plane ($t=0$) represents the present. In the diagram, we can draw worldlines, which are the locus of all events $(x,y,ct)$ traversed by a particle that passes through $x=y=0$ at $t=0$. The worldlines of light rays or luxons ($v=c$) that pass through the origin are straight lines that form angles of $45^\circ$ with the $x$ axis. Extending these lines around the $ct$ axis produces the \textit{light cone}, which divides spacetime into three regions: region I, located in the future and inside the light cone; region II, located in the past and inside the light cone; and region III, located outside the light cone. The worldlines of bradyons ($v<c$) can be drawn within regions I and II, whereas the worldlines of tachyons ($v>c$) lie in region III. Thus, for a bradyon, region III is forbidden, whereas for a tachyon, regions I and II are forbidden.\\

\begin{figure}[H]
\centering
\includegraphics[width=0.7\textwidth]{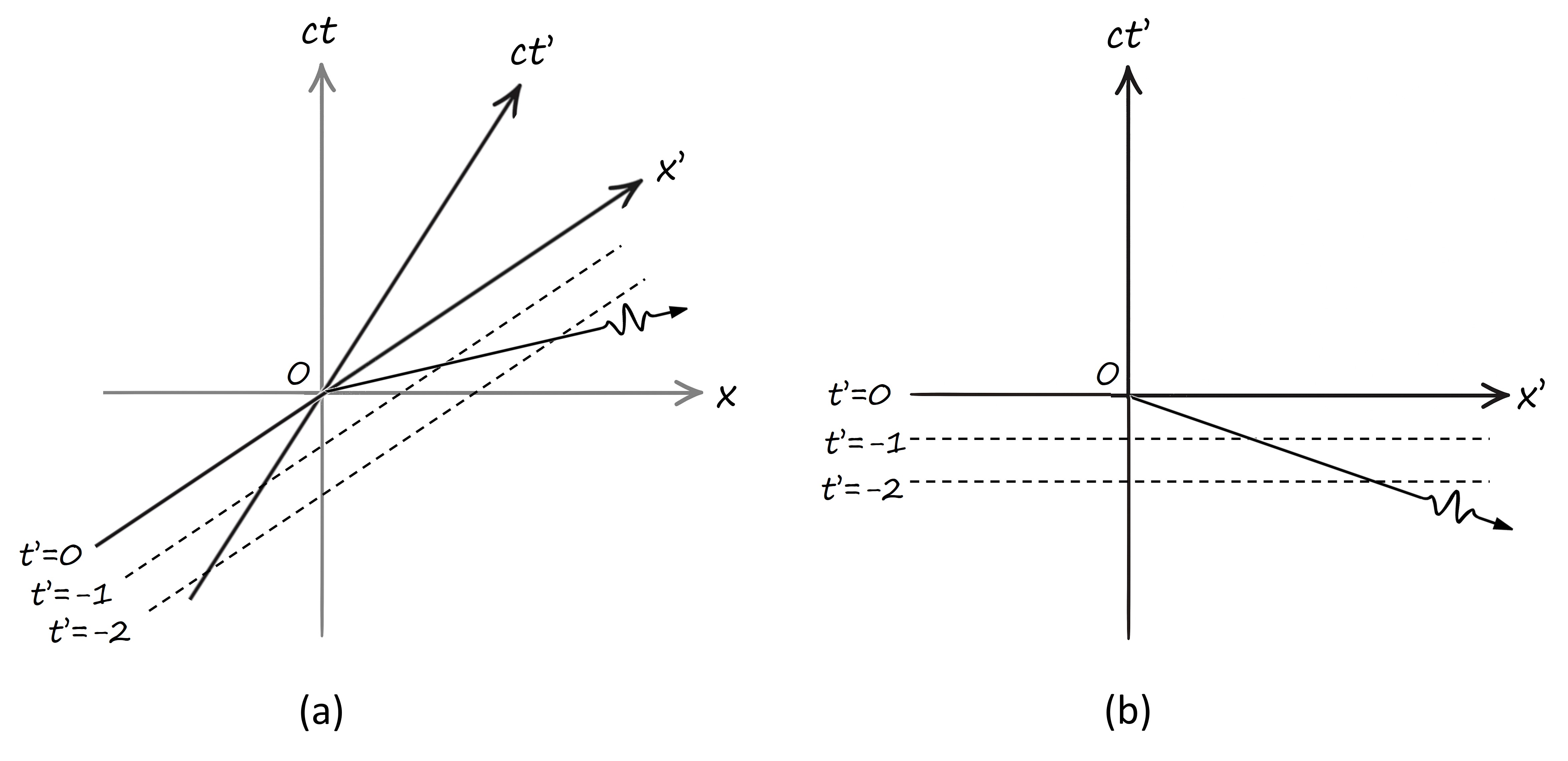}
\caption{(a) Viewed from $S$, a tachyon moves forward in time, but viewed from $S'$ it travels into the past, intersecting lines that represent increasingly negative values of $t'$. (b) If we assume that $S'$ is at rest, the tachyon's travel backward in time can be seen more clearly.}
\end{figure}

Let us analyze the worldline of a tachyon emitted from the common origin of two inertial reference frames $S$ and $S'$, where $S$ is at rest and $S'$ moves with constant positive speed relative to $S$ along the common $x-x'$ axes. For simplicity, we restrict the analysis to uniform motion along the $x$ axis, so that the worldlines are straight lines contained in the $x-ct$ plane. It can be shown that if $S$ is an orthogonal system, $S'$ will be a non-orthogonal system (see Appendix). Figure 3 (a) illustrates the situation, where we have drawn two dashed straight lines parallel to the $x'$ axis for $t'<0$, representing two events that occur at constant time in the past of $S'$. It can be seen that the worldline of the tachyon crosses the dashed lines backwards; that is, as the tachyon moves forward, it intersects lines representing increasingly negative values of $t'$. This means that, according to $S'$, the tachyon travels backward in time! However, it is important to note that, according to $S$, the tachyon moves forward in time. Thus, when a tachyon travels into the past, it does not do so with respect to all inertial frames.\\

\begin{figure}[H]
\centering
\includegraphics[width=0.3\textwidth]{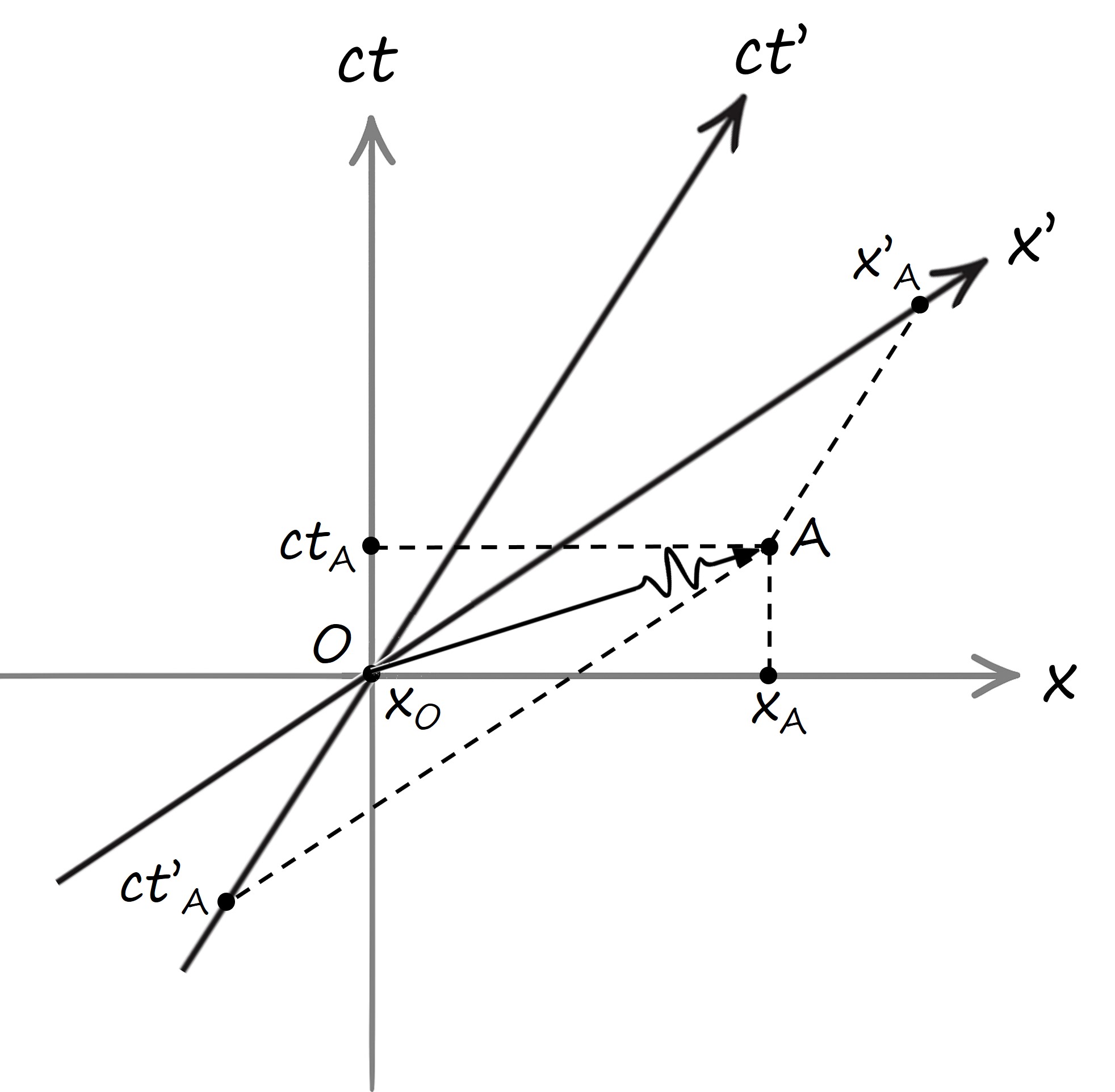}
\caption{We can always find a reference frame with respect to which a tachyon travels backward in time.}
\end{figure}

Since in SR all inertial frames are equivalent, we can assume that $S'$ is at rest, which allows us to redraw the tachyon's worldline with respect to $S'$, obtaining the simplified spacetime diagram shown in Fig. 3(b). We can therefore reinterpret the situation from the point of view of $S'$.\\

We can arrive at the previous conclusions analytically. To do so, we use the Lorentz transformation (see Appendix) for the time interval measured between $S$ and $S'$, where $S'$ moves along the common $x-x'$ axes with constant positive speed $V$ relative to $S$~[1]:

\begin{equation}
\Delta t' =
\gamma\left(\Delta t-\frac{V}{c^2}\Delta x\right)
=
\gamma\left(1-\frac{V}{c^2}\frac{\Delta x}{\Delta t}\right)\Delta t.
\label{eq:4}
\end{equation}

Let us return to Fig. 3(a), but represent in it all the relevant events needed to describe mathematically the tachyon's travel into the past, as illustrated in Fig. 4. According to Fig. 4, from the point of view of $S$, we have $\Delta x=x_A-x_O$ and $\Delta t=t_A-t_O$. On the other hand, the speed $v$ of the tachyon relative to $S$ is the slope of the corresponding straight line, so that $v=\Delta x/\Delta t>c$. Substituting this result into Eq. (4), we obtain

\begin{equation}
\Delta t' =
\gamma\left(1-\frac{Vv}{c^2}\right)\Delta t.
\label{eq:5}
\end{equation}

But $\Delta t>0$ and $\gamma>0$, so the sign of $\Delta t'$ depends on the quantity in parentheses. It is easy to see that when $Vv/c^2>1$, this quantity is negative. That is, when $V>c^2/v$, the time taken by the tachyon to move between events $O$ and $A$ is negative, which implies that, according to $S'$, the tachyon travels into the past, whereas according to $S$, the tachyon travels into the future between $O$ and $A$. Thus, by appropriately choosing the relative speed $V$, we can always find an inertial reference frame with respect to which the tachyon travels backward in time. For example, for $v=2c$ in Eq. (5), we obtain $c^2/v=c/2$, so that the relative speed between $S$ and $S'$ must be $V>c/2$.\\

Finally, note that the relation $V>c^2/v$ guarantees that the relative speed $V$ is always less than $c$, since $v>c$.

\subsection{Tachyons and causal paradoxes}

We can reformulate the conclusions of the previous subsection in terms of causality, noting that the cause-and-effect relationships between $S$ and $S'$ are reversed. Indeed, while in $S$ the cause (the emission of the tachyon at $O$) precedes its effect (its arrival at $A$), in $S'$ the opposite occurs, since the effect precedes its cause. This suggests the following question: can we use tachyons to send messages backward in time that alter the past? Can such an alteration affect the future?\\

To address these questions, let us imagine a person who travels into the past and kills their own grandfather before the conception of their father or mother; this prevents the time traveler from existing, producing a blatant logical contradiction, since the traveler must exist in order to kill their grandfather. This is the \textit{grandfather paradox}, and although we have described it in the context of a crime, in general terms it refers to any action that alters the past, leading to conflicts with causality.\\

We can recreate a situation analogous to the grandfather paradox, although less dramatic, using tachyons. Imagine a spaceship moving at constant speed in its own inertial reference frame, so that the worldline of the spaceship is a straight line perpendicular to the plane of the diagram. We can use Fig. 3(b) as a basis for constructing a spacetime diagram for the spaceship, shown in Fig. 5. The spaceship is programmed to send a tachyon backward in time at time $t_2$. The tachyon is reflected by a mirror $M$ oriented so that it continues propagating backward in time, such that its trajectory intercepts the spaceship at time $t_1<t_2$. The spaceship is equipped with a device that detects tachyons and is programmed to destroy the spaceship if one is detected. As shown in Fig. 5, the spaceship detects the tachyon at $t_1$ and destroys itself. Then, there is no spaceship to emit a tachyon at time $t_2$: the spaceship exists and does not exist at $t_2$!\\

\begin{figure}[H]
\centering
\includegraphics[width=0.3\textwidth]{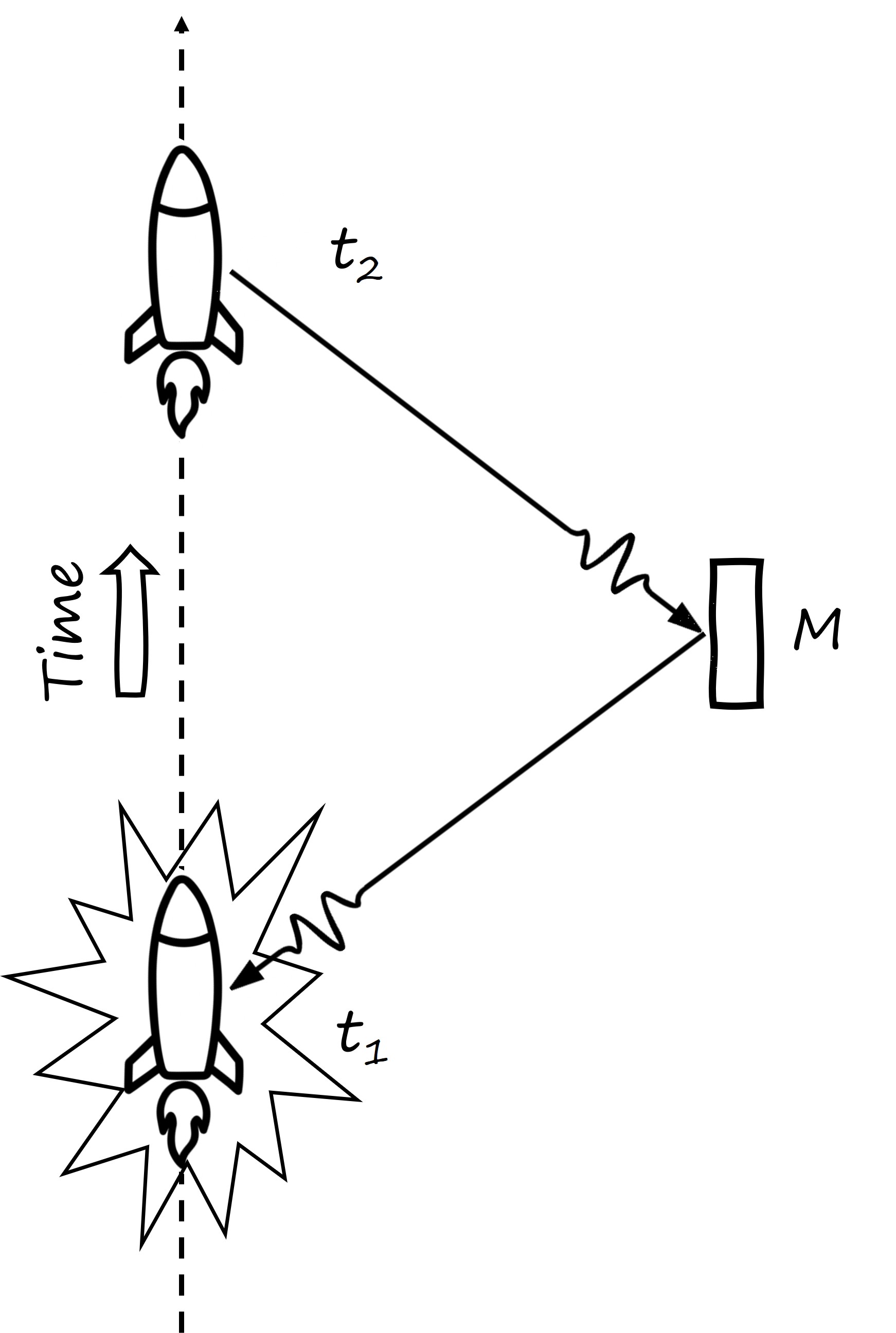}
\caption{A tachyon emitted at time $t_{2}$ by a spaceship travels backward in time to time $t_{1}$, causing the spaceship to self-destruct. Thus, the spaceship both exists and does not exist at $t_{2}$.}
\end{figure}

The problem raised by the paradox admits several possible solutions [7]. The simplest is to assume that the mere presence of causal paradoxes demonstrates that tachyons cannot exist. However, this position is too radical and, strictly speaking, does not solve the paradox but rather dissolves it. Beyond this possibility, three main approaches have been proposed, which are summarized in Fig. 6:

\begin{itemize}
    \item \textbf{Self-consistency principle }[8]. Only events compatible with a consistent history of the universe can occur. In the case of the spaceship, this means that its self-destruction cannot be part of a history in which the same spaceship must subsequently emit the tachyon that causes its destruction. The paradox is therefore avoided by restricting the physically possible histories to those that are self-consistent.

    \item \textbf{Many-worlds interpretation }[9]. An intervention in the past gives rise to a new timeline or parallel universe. In this case, the tachyon could indeed destroy the spaceship, but that destruction would occur in a history different from the one in which the spaceship emitted the tachyon, thereby avoiding any contradiction.

    \item \textbf{Chronology protection conjecture} [10]. The laws of physics would prevent processes that lead to causal paradoxes. In the case of the spaceship, some physical mechanism would prevent the tachyon from being sent into the past under the conditions necessary to cause its self-destruction. The paradox is not resolved by restricting the possible histories, but by physically preventing the situation that would give rise to it.
\end{itemize}

So far, there is no consensus as to which of these solutions to the grandfather paradox is the most plausible. In any case, the purpose of this section has not been to resolve these questions, but rather to show that the hypothesis of the existence of tachyons naturally leads to profound questions about the structure of spacetime and the limits of SR.

\begin{figure}[H]
\centering
\includegraphics[width=0.6\textwidth]{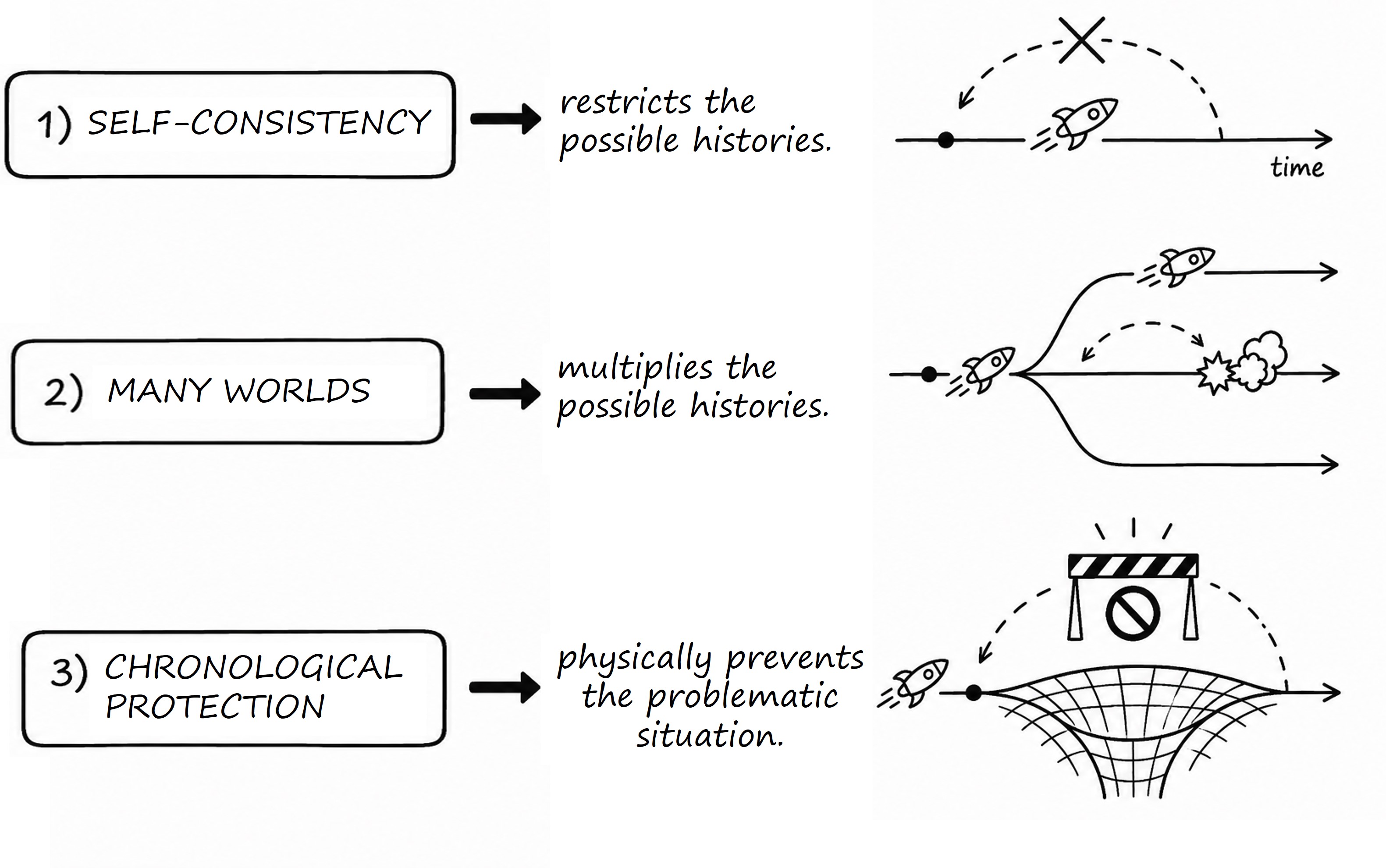}
\caption{Three proposals for addressing causal paradoxes associated with time travel: self-consistency, many worlds, and chronology protection.}
\end{figure}

\section{Educational considerations}

Tachyons constitute a valuable resource for teaching SR because they require students to apply the principles of the theory in unusual situations that challenge their intuition [11]. Another educational advantage of tachyons is that they transform questions arising from science fiction into physical problems that can be rigorously analyzed using the tools of SR. Questions such as ``Is it possible to travel into the past?'', ``Can something exist that moves faster than light?'' or ``Is it possible to alter causality?'' immediately arouse students' interest and provide an excellent opportunity to discuss the true scope of SR.\\

\begin{table}[ht]
\centering
\small
\caption{Tachyons as an educational resource for teaching SR.}
\label{tab:educational}
\begin{tabular}{p{0.22\textwidth} p{0.35\textwidth} p{0.35\textwidth}}
\hline
\textbf{SR concept} & \textbf{What do tachyons contribute?} & \textbf{Possible classroom discussion} \\
\hline

Speed limit &
They help students understand that the speed of light acts as a boundary between different classes of massive particles. &
Why can a bradyon not be accelerated to $c$? Why can a tachyon not be slowed down to $c$? \\

Spacetime diagrams &
They facilitate the geometric interpretation of subluminal and superluminal trajectories, as well as the physical meaning of the light cone. &
Draw the worldlines of a bradyon, a luxon, and a tachyon, identifying the regions of spacetime accessible to each. \\

Lorentz transformations &
They show that different observers may disagree about the temporal order of certain events. &
Analyze under what conditions one observer concludes that a tachyon travels into the past while another observes it moving into the future. \\

Causality &
They naturally introduce discussion of the relationship between cause and effect and the difficulties that arise when superluminal motion is considered. &
Analyze the spaceship paradox and discuss the different proposals for resolving or dissolving it. \\

Theory and evidence &
They allow students to distinguish between mathematical consistency and experimental evidence, showing that a theory can admit solutions whose physical existence has not yet been verified. &
Should the existence of a physical entity be accepted solely because a theory permits it? What role does experimental evidence play? \\

\hline
\end{tabular}
\end{table}

Table~\ref{tab:educational} summarizes some of the main concepts of SR whose learning can be enriched through the study of tachyons. Rather than constituting an independent topic, tachyon physics can be understood as an educational resource that allows students to review and deepen the foundations of Einstein's theory from a novel and highly motivating perspective.\\

The examples included in Table~\ref{tab:educational} do not exhaust the educational possibilities offered by tachyon physics. On the contrary, they represent only some of the multiple opportunities that teachers can adapt and expand according to the objectives and characteristics of their courses. In this sense, the table should be understood as a starting point rather than as an exhaustive list. Beyond the specific concepts that can be addressed, tachyons foster learning based on critical reflection. Rather than simply applying equations, students must interpret spacetime diagrams, analyze thought experiments, compare different explanations, and critically evaluate their physical consequences [3]. In this way, tachyons not only contribute to a better understanding of SR, but also promote skills associated with scientific thinking, such as argumentation, critical analysis, and hypothesis evaluation.\\

Finally, it is important to emphasize that the educational value of tachyons does not depend on whether these particles actually exist. As with many thought experiments used in physics, their usefulness lies in providing a fruitful context for exploring the logical consequences of a theory and testing students' understanding of its fundamental principles.

\section{Final remarks}

As shown in this work, tachyons provide an unusual and attractive context for exploring some of the deeper concepts of SR. Their study allows central concepts of SR, such as the role of the speed of light, the existence of superluminal speeds, the structure of spacetime, Lorentz transformations, and causal relationships, to be discussed in an integrated way, promoting reflection, debate, and critical analysis. As with many thought experiments used in physics, the value of tachyons does not lie in whether they actually exist, but rather in the fact that they require the principles of the theory to be applied rigorously in situations that challenge intuition.\\

It is hoped that this work will contribute to incorporating tachyon physics as a resource for teaching SR, offering teachers and students a different and motivating perspective for deepening their understanding of one of the fundamental theories of modern physics.

\appendix
\section*{Appendix: Spacetime and Lorentz transformations}

\setcounter{equation}{0}
\renewcommand{\theequation}{A\arabic{equation}}

Consider two inertial reference frames, $S$ and $S'$, where $S'$ moves at constant speed $v$ relative to $S$ along the common $x-x'$ axes. The Lorentz transformations, which relate the position coordinates $x$, $x'$ and time coordinates $t$, $t'$ measured in $S$ and $S'$, are:

\begin{equation}
x' = \gamma(x-vt),
\label{eq:A1}
\end{equation}

\begin{equation}
ct' = \gamma\left(ct-\frac{vx}{c}\right).
\label{eq:A2}
\end{equation}

A Lorentz transformation between two reference frames with relative speed $v$ involves passing from an orthogonal system to a non-orthogonal one.\\

To find the position of the $ct'$ axis relative to $ct$, we set $x'=0$ in Eq.~(A1), which gives the origin of $S'$: $x=vt$. Solving for $t$ and multiplying both sides of the equality by $c$, we obtain:

\begin{equation}
ct = \left(\frac{c}{v}\right)x.
\label{eq:A3}
\end{equation}

This is the equation of a straight line with slope $c/v$ relative to the $x$ axis. To find the position of the $x'$ axis relative to $x$, we set $ct'=0$ in Eq.~(A2), which again gives the origin of $S'$:

\begin{equation}
ct = \left(\frac{v}{c}\right)x.
\label{eq:A4}
\end{equation}

This is the equation of a straight line with slope $v/c$ relative to the $x$ axis. Thus, the $x'$ and $ct'$ axes are inclined relative to the $x$ and $ct$ axes, and therefore the Lorentz transformation involves passing from an orthogonal coordinate system to a non-orthogonal one, as illustrated in Fig. A1.

\setcounter{figure}{0}
\renewcommand{\thefigure}{A\arabic{figure}}

\begin{figure}[H]
\centering
\includegraphics[width=0.45\textwidth]{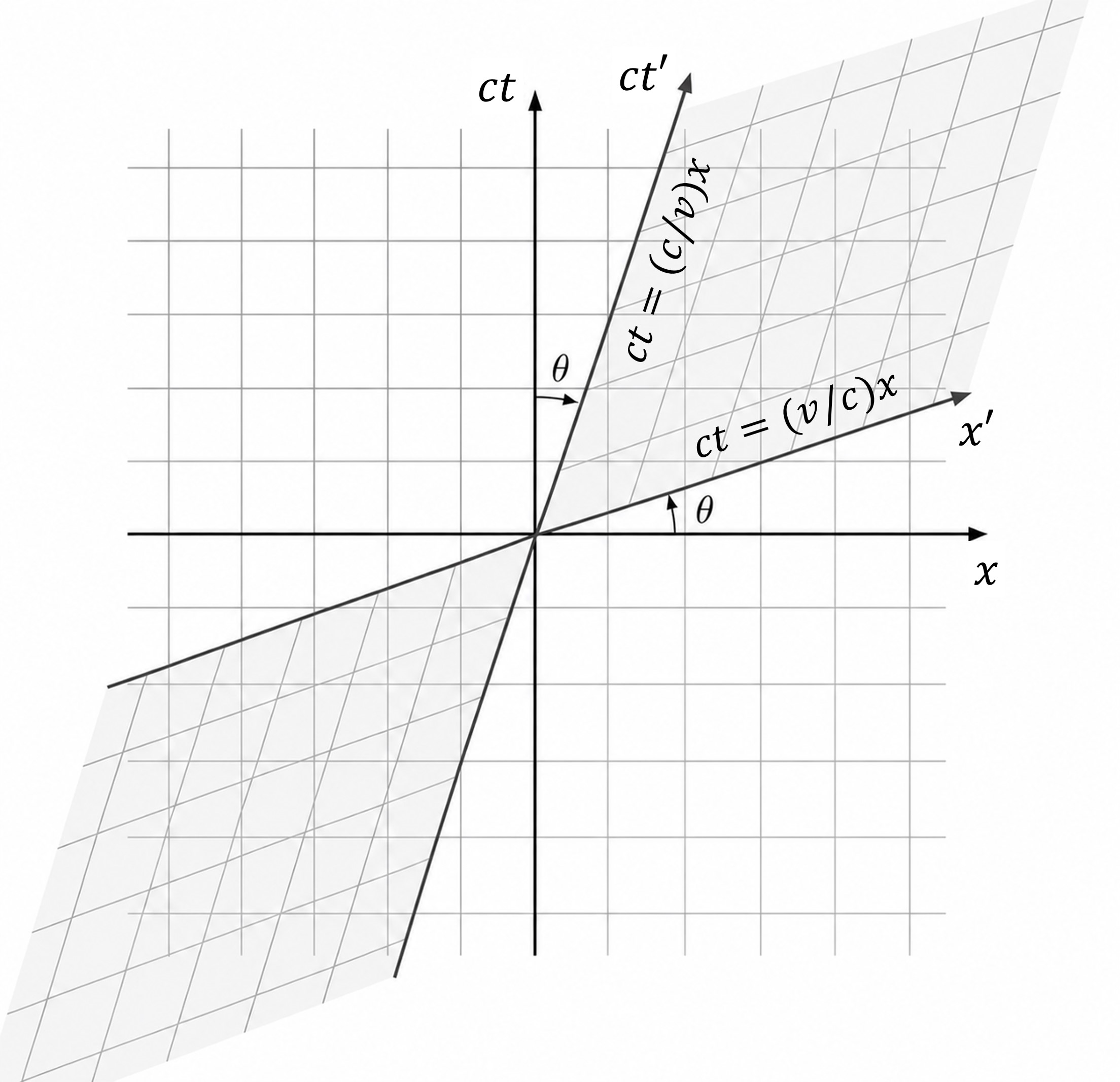}
\caption{Spacetime diagram illustrating the Lorentz transformation.}
\label{fig:appendix}
\end{figure}

\section*{Acknowledgements}

ChatGPT (GPT-5.6, OpenAI) was used to assist with language editing, improve the clarity and structure of the manuscript, and identify and format bibliographic references. The author takes full responsibility for the content of the manuscript.

\end{document}